# Tailoring Ultrafast Optothermal and Surface Plasmon Polariton Regimes in Nickel via Double-Pulse Femtosecond Excitation and Neural Surrogate Modelling

George D. Tsibidis[1,a)]

[1] *Institute of Electronic Structure and Laser (IESL), Foundation for Research and Technology (FORTH), Vassilika Vouton, 70013, Heraklion, Crete, Greece*

a) Authors to whom correspondence should be addressed: tsibidis@iesl.forth.gr

**ABSTRACT**

Ultrafast double-pulse laser irradiation provides a versatile methodology of tailoring transient electronic excitation, lattice heating, and surface plasmon polariton propagation on transition-metal surfaces, however, identifying optimal operating regimes across coupled optical, thermal and plasmonic metrics remains computationally demanding. In this work, we investigate the multiscale response of bulk nickel across irradiation wavelengths $\lambda_L \in [248, 1030]$ nm and interpulse delays $\Delta\tau \in [0, 10]$ ps up to the melting threshold by coupling an eight-output deep neural network surrogate with analytical air-Ni SPP dispersion relations. An efficient feedforward surrogate reproduces all eight thermophysical and transient dielectric quantities across dense parameter grids with high precision, resolving the spectral crossover from ultraviolet/visible $3d \longrightarrow sp$ interband absorption to near-infrared Drude-dominated metallic reflection alongside electron-phonon thermalization dynamics on the ~1-2 ps timescale. Moreover, the predicted melting thresholds (~0.06-0.16 $J/cm^2$), absorptivity profiles and relaxation dynamics agree quantitatively with established single- and double-pulse experimental and theoretical results across ultraviolet to near-infrared regimes. The evaluation of normalized indices across the $(\lambda_L, \Delta\tau)$ plane reveals five physically distinct multi-objective operating regimes characterising energy-efficient surface structuring, non-equilibrium hot-electron and magneto-plasmonic modulation, pulse-to-pulse coupling stability and coherent multi-cycle SPP propagation for uniform laser-induced periodic surface structures and tightly confined near-field sensing.

Controlling energy deposition and transient optical properties during femtosecond laser irradiation of transition metals is critical to precision laser nanofabrication [1, 2], ultrafast magneto-plasmonics [3], ultrafast demagnetization [4-8] and the deterministic formation of laser-induced periodic surface structures (LIPSS) [9, 10]. In particular, in bulk nickel (Ni), irradiation across the ultraviolet-to-near-infrared spectrum spans fundamentally distinct electronic regimes: short-wavelength photons ($\lambda_L \approx$ 248-450 nm) efficiently drive vertical interband transitions from occupied $3d$ bands below the Fermi level into unoccupied $sp$ conduction states, whereas near-infrared wavelengths ($\lambda_L \approx$800-1030 nm) are dictated predominantly by intraband Drude free-carrier dynamics and strong metallic reflection. When excitation is delivered via the employment of temporally separated pulses with interpulse delay $\Delta\tau$ ranging from sub-picosecond non-equilibrium timescales to 10 ps, the interplay between electron-phonon thermalization (characteristic relaxation time ~1-2 ps [11]) and temperature-dependent dielectric permittivity [12] determine both the melt threshold and the conditions required to excite surface plasmon polaritons (SPPs). Because competing technological objectives such as minimizing ablation/melting fluence, maximizing transient electron temperature, controlling pulse-to-pulse absorptivity or extending SPP coherence cannot be simultaneously optimized for a unique combination of operating conditions, a unified framework capable of resolving multi-objective constraints across $(\lambda_L, \Delta\tau)$ space is essential for the development of an efficient predictive process design.

To construct a computationally efficient and differentiable representation of this two-dimensional parameter space while preserving the underlying multiphysics coupling, we develop a data-driven neural surrogate model trained on an eight-component vector of thermophysical and optical responses, evaluated up to the onset of lattice melting ($T_{\text{melt}} = 1728$ K) in Ni. These data were obtained via the use of a Two Temperature Model (TTM) for Ni [12-14] which describes the absorption of optical radiation by the electrons, electron excitation and the energy transfer between the electron and lattice subsystems [15]

$$
\begin{array}{lcc}
C_e^{(m)} \frac{\partial T_e^{(m)}}{\partial t} & = & \vec{\nabla} \cdot \left(k_e^{(m)} \vec{\nabla} T_e^{(m)}\right) - G_{eL}^{(m)} \left(T_e^{(m)} - T_L^{(m)}\right) + S^{(m)} \\
C_L^{(m)} \frac{\partial T_L^{(m)}}{\partial t} & = & \vec{\nabla} \cdot \left(k_L^{(m)} \vec{\nabla} T_L^{(m)}\right) + G_{eL}^{(m)} \left(T_e^{(m)} - T_L^{(m)}\right)
\end{array}
\tag{1}
$$

where the subscript ‘*m*’ indicates the metal film. In Eqs.1, $T_e^{(m)}$ and $T_L^{(m)}$ stand for the electron and lattice temperatures, respectively, of the metal. The thermophysical properties of the metal such as the electron $C_e^{(m)}$ (or lattice $C_L^{(m)}$) volumetric heat capacities, electron $k_e^{(m)}$ $\left(= k_{e0}^{(m)} \frac{B_e T_e^{(m)}}{A_e (T_e^{(m)})^2 + B_e T_L^{(m)}}\right)$ heat conductivity (or $k_L^{(m)}$ that stands for the lattice heat conductivity) while all thermophysical properties including electron-phonon coupling strengths $G_{eL}^{(m)}$, $A_e$, $B_e$ and other model parameters that appear in TTM are time dependent [11, 16]. The quantity $S^{(m)}$ represents the source term accounting for the energy transferred from the laser beam to the metal surface. This energy input is responsible for exciting electron carriers within the solid and, thus, initiating the associated energy-transfer processes. However, the laser-induced energy deposition is not confined to the surface, as a fraction of the absorbed energy is dissipated within the material volume [13, 14, 17]. To account for both spatial beam profiling and temporal pulse separation in the energy-deposition term, the surface source distribution for a Gaussian double-pulse excitation is formulated in Eq. (2)

$$
S^{(m)}(x, y, z = 0, t) = (1 - R(x, y, z = 0, \mathrm{t})) \frac{2\sqrt{\ln 2}}{\sqrt{\pi}\tau_p} \frac{\alpha F}{2} e^{-\left(\frac{2(\mathrm{x}^2 + y^2)}{R_0^2}\right)} \left(e^{-4 \ln 2 \left(\frac{t - 3\tau_p}{\tau_p}\right)^2} + e^{-4 \ln 2 \left(\frac{t - \Delta\tau - 3\tau_p}{\tau_p}\right)^2}\right) \tag{2}
$$

where $\alpha, R, F, \tau_p$ stand for the absorption coefficient, reflectivity, fluence, pulse duration, respectively. It should be noted that the reflectivity employed in Eq. (2) is derived from a time-dependent formulation of the dielectric function [12] which provides a more rigorous and physically consistent description of the material’s optical response under laser irradiation.

Solving the TTM for a pulse duration of $\tau_p$=170 fs, we generate a dataset across a structured ($\lambda_L$, $\Delta\tau$) grid spanning 40 wavelengths from 248 to 1030 nm and 52 pulse separations from 0 to 10 ps (with dense sub-200 fs sampling at 0, 50, 70, 100, 150, and 180 fs to resolve early non-equilibrium carrier dynamics), the target vector captures eight critical observables: the melting threshold fluence $F_{th}$, the maximum transient electron temperature $T_e^{max}$, the time required to reach peak electron temperature $t^{T_e^{max}}$, the lattice melting onset time $t^{T_{melt}}$, the minimum and maximum transient absorptivities min($A$) and max($A$), respectively, the maximum real part of the transient dielectric permittivity $\varepsilon_r^{max}$(=max(Re[$\varepsilon$])) and the corresponding imaginary permittivity $\varepsilon_i^{max}$(=max(Im[$\varepsilon$])) evaluated at the time point where Re[$\varepsilon$]= $\varepsilon_r^{max}$). At this moment of maximum non-equilibrium carrier excitation, Re[$\varepsilon$] reaches its least negative value (weakest metallic screening) while Im[$\varepsilon$] attains its maximum (strongest dissipative damping). This criterion is aimed to allow the strongest laser-induced modification of the optical response and provide a lower-bound value for bound surface plasmon polariton (SPP) condition (Re[$\varepsilon$]<-1), propagation length and coherent oscillation quality under peak electronic heating [18]. Our results (see below) demonstrate that this complex permittivity state directly determines whether bound surface plasmon polaritons are supported along the interface, establishing the physical role of this coupling across the resulting plasmonic regimes.

The dataset used to develop the surrogate model is partitioned randomly into training (70%), validation (15%) and test (15%) subsets with input and target variables standardized to zero mean and unit variance using training-set statistics. The surrogate model employs a fully connected feedforward artificial neural network comprising a two-neuron input layer, three hidden layers with 128, 128 and 64 neurons, respectively and an output layer with eight neurons corresponding to the thermophysical and optical response quantities. Each hidden layer is followed by a hyperbolic tangent (tanh) activation function, introducing nonlinear transformations and enabling the network to capture complex dependencies between the laser operating parameters [19, 20]. The fully connected layers perform successive weighted transformations with trainable biases while the smooth and continuously differentiable tanh activations facilitate gradient-based sensitivity analysis and optimization. The network is trained using the Adam optimizer with validation-loss checkpointing to mitigate overfitting [21]. The resulting smooth input-output mapping enables efficient exploration of the response landscape and subsequent multi-objective optimization. The resulting architecture provides a differentiable, multi-output surrogate representation of the coupled optothermal and plasmonic responses across the wavelength *vs* pulse-delay parameter space.

Evaluated across both the full design grid and the test partition, the trained neural surrogate achieves high predictive accuracy ($R^2$>0.9998 across both training and testing cases) across all eight physical quantities, enabling instantaneous reconstruction of continuous, high-resolution response surfaces over a dense 200×200 ($\lambda_L$, $\Delta\tau$) grid (see Supplementary Material). An investigation of the resulting contour distributions shown in Fig. 1,2 illustrate the underlying ultrafast physical phenomena and optothermal changes of bulk Ni across spectral and temporal coordinates. More specifically, the melting threshold fluence $F_{th}$ (Fig. 1a) and the four optical and dielectric observables min($A$) (Fig. 1e), max($A$) (Fig. 1f), $\varepsilon_r^{min}$(Fig. 2a) and $\varepsilon_i^{min}$ (Fig. 2b) demonstrate a predominantly spectral variation along the $\lambda_L$-axis reflecting the underlying electronic band structure of bulk Ni. In Fig.2c, the temporary varying dielectric parameter at $F_{th}$=0.115 J/cm$^2$ for $\lambda_L$=600 nm, $\Delta\tau$=1 ps is illustrated. In the spectral region between ultraviolet and $\lambda_L$ < 450 nm, intense $3d \rightarrow sp$ interband transitions increase both min($A$) and max($A$) above 0.45-0.65 allowing a significantly larger fraction of incident optical energy to be absorbed by the electronic subsystem and reducing the fluence $F_{th}$ required for the lattice to reach the melting point (Fig. 1a). By contrast, for laser wavelengths close to the near-infrared ($\lambda_L \rightarrow 1030$ nm) interband absorption is suppressed in favor of free-carrier Drude screening, reducing absorptivity, increasing $F_{th}$ and yielding strongly negative real permittivities ($\varepsilon_r^{max}$) (reaching very small values -18) which is a characteristic of a pronounced metallic response. By contrast, the transient electronic temperature and characteristic timing maps $T_e^{max}$ (Fig. 1b), $t^{T_e^{max}}$ (Fig. 1c) and $t^{T_{melt}}$ (Fig. 1d) manifests predominantly variation along the $\Delta\tau$ axis, reflecting the governing role of electron-phonon relaxation dynamics. Along the temporal axis, increasing $\Delta\tau$ beyond the ~1-2 ps electron-phonon relaxation window allows partial cooling of the electron system between pulses which systematically lowers $T_e^{max}$, delays $t^{T_e^{max}}$ and $t^{T_{melt}}$ (Figs. 1c-d) and attenuates variations in transient absorptivity, $\Delta A$ = max($A$)-min($A$). The predicted response patterns reproduce established experimental and theoretical results across limiting regimes including ultraviolet-to-near-infrared melting thresholds, the interband-to-Drude absorptivity crossover and the ~1-2 ps electron-phonon relaxation timescale across delays up to 10 ps; a detailed quantitative comparison with previous literature is provided in the Supplementary Material.

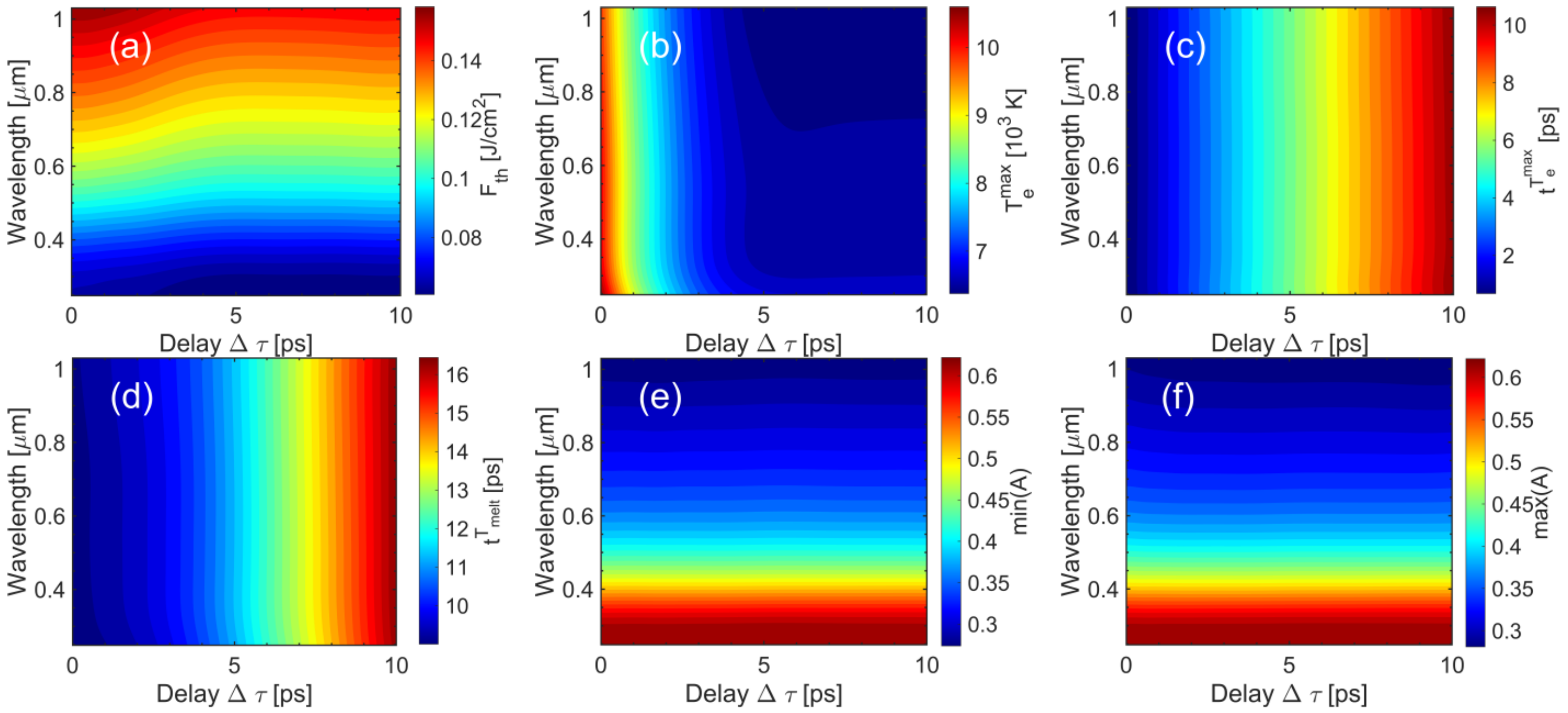

**Figure 1:** Neural surrogate predictions across interpulse delay $\Delta\tau$ in [0, 10] ps and laser wavelength $\lambda_L$ in [0.248, 1.03] μm for bulk Ni at the melting threshold: (a) $F_{th}$, (b) $T_e^{max}$, (c) $t^{T_e^{max}}$, (d) $t^{T_{melt}}$, (e) min($A$), (f) max($A$).

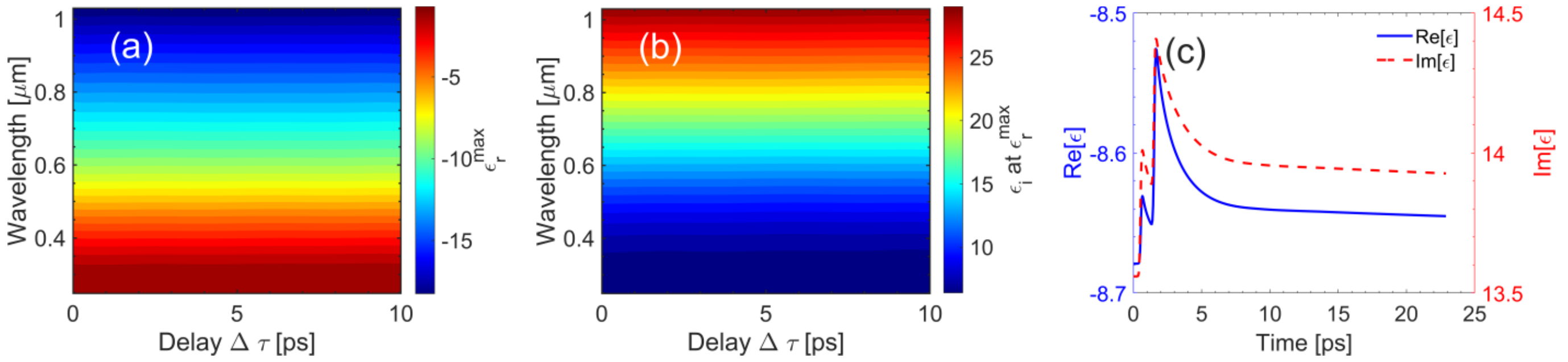

**Figure 2:** Neural surrogate predictions across interpulse delay $\Delta\tau$ in [0, 10] ps and laser wavelength $\lambda_L$ in [0.248, 1.03] μm for bulk Ni at the melting threshold: (a) $\varepsilon_r^{max}$, (b) $\varepsilon_i^{max}$. (c) TTM calculation for $\varepsilon_r^{max}$, $\varepsilon_i^{max}$ at $F_{th}$=0.115 J/cm$^2$ for $\lambda_L$=600 nm, $\Delta\tau$=1 ps.

To connect the surrogate-predicted non-equilibrium permittivity $\varepsilon_{Ni} = \varepsilon_r^{max} + i\varepsilon_i^{max}$ to plasmonic behaviour at an air-Ni boundary ($\varepsilon_d = 1$), we evaluate the complex in-plane SPP wavevector $k_{SPP} = k_0[\varepsilon_{Ni}\varepsilon_d/(\varepsilon_{Ni} + \varepsilon_d)]^{1/2}$ across the metallic domain satisfying Re[$\varepsilon$] < -1 where $k_0 = 2\pi/\lambda_L$ denotes the free-space wavenumber and the passive branch (Re[$k_{SPP}$] >

0, $\mathrm{Im}[k_{\mathrm{SPP}}] > 0$) is applied. From $k_{\mathrm{SPP}}$, three characteristic spatial scales can be defined [22]: the $1/e$ intensity propagation length $L_{\mathrm{SPP}} = (2\,\mathrm{Im}[k_{\mathrm{SPP}}])^{-1}$, the surface plasmon wavelength $\Lambda_{SPP} = 2\pi/\mathrm{Re}[k_{\mathrm{SPP}}]$ and the transverse dielectric skin depth in air $\delta_{air} = (\mathrm{Re}[(k_{\mathrm{SPP}}^2 - \varepsilon_{\mathrm{d}} k_0^2)^{1/2}])^{-1}$, as well as the dimensionless plasmonic ratio $R_{SPP} = L_{\mathrm{SPP}}/\Lambda_{\mathrm{SPP}} = \mathrm{Re}[k_{\mathrm{SPP}}]/(4\pi\mathrm{Im}[k_{\mathrm{SPP}}])$ which defines the number of coherent plasmonic cycles sustained prior to ohmic attenuation. By normalizing each physical parameter onto [0, 1] across the parameter grid (normalization is denoted by the hat-symbol on top of each parameter provided by $\hat{X} \equiv \frac{X - X_{min}}{X_{max} - X_{min}}$), we introduce five dimensionless multi-objective performance indices: $I1 = (1-\widehat{F_{th}})\,\widehat{\max(A)}$, $I2 = \widehat{T_e^{max}}\,|\varepsilon_r^{max}|/\widehat{\varepsilon_i^{max}}$, $I3 = (1-\Delta\hat{A})\,\widehat{\max(A)}\,\mathrm{H}(-\varepsilon_r^{min} - 1)$ [i.e. H(x) stands for a Heaviside function which is 0 (or 1) for x<0 (or x>0)], $I4 = \widehat{R_{SPP}}\,(1-\Delta\hat{A})$ and $I5 = (1-\widehat{\delta_{air}})\,\widehat{T_e^{max}}$ each representing a distinct balance between optical absorption, electronic non-equilibrium and SPP propagation (Fig. 2):

A. <u>Index I1:</u> The product of the normalized peak absorptance $(1-\widehat{F_{th}})$ and $\widehat{\max(A)}$ provides a measure that maximizes optical energy coupling while preserving a margin below the normalized melting threshold, $\widehat{F_{th}}$. This index characterizes efficient, sub-melting energy deposition, highlighting parameter regimes that maximize optical absorption while minimizing proximity to thermal damage. As illustrated in Fig. 3a, Index I1 exhibits its highest values across the ultraviolet-to-short-visible spectrum ($\lambda_L$~248-400 nm) attaining a distinct maximum at $\lambda_L$=248 nm and $\Delta\tau$=10.0 ps before decreasing monotonically toward longer wavelengths ($\lambda_L$~800-1030 nm) with relatively weak variation across $\Delta\tau$ in [0,10] ps. This distribution describes, where a strong optical absorptivity is balanced against a substantial margin below the melting threshold $T_{\mathrm{melt}}$. In particular, high-energy ultraviolet photons couple directly into the dense $3d \rightarrow sp$ interband transition manifold to maximize energy coupling per incident photon while a high pulse separation allows controlled lattice heating toward 1728 K without reflective losses, making this regime ideal for low-fluence, energy-efficient surface nanopatterning with minimal collateral heat-affected zones.

B. <u>Index I2:</u> Combining normalized peak electron temperature $\widehat{T_e^{max}}$ with $|\varepsilon_r^{max}|/\widehat{\varepsilon_i^{max}}$ evaluated at the same timepoint $t^{T_e^{max}}$ directly couples electronic excitation to the ratio of reactive metallic screening to dissipative damping. Evaluating both real and imaginary parts at the same timepoint avoids mixing mismatched non-equilibrium electron and lattice states. Index I2 measures how strongly an excited electron population sustains metallic polarization relative to ohmic and interband damping at the moment of peak negative real permittivity. As shown in Fig. 3b, Index I2 exhibits a sharp, localized maximum in the visible spectrum at $\lambda_L$=617.4 nm and zero pulse delay, followed by a rapid decay as $\Delta\tau$ extends into the picosecond regime and a broad, low-to-moderate plateau across longer delays and shorter wavelengths. That peak describes I2 which maximizes the product of peak electronic excitation $T_e^{max}$ and the reactive-to-dissipative dielectric ratio $|\varepsilon_r^{max}|/\widehat{\varepsilon_i^{max}}$. In particular, overlapping the two pulses before electron-phonon relaxation establishes pronounced electronic non-equilibrium while preserving a strongly negative $\varepsilon_r^{max}$ against interband and scattering losses; as $\Delta\tau$ increases, progressive carrier thermalization and lattice coupling broaden dissipative damping, thereby establishing zero-delay visible excitation ($\lambda_L$=617.4 nm) as an optimal operating window for ultrafast hot-electron generation and active magneto-plasmonic modulation.

C. <u>Index I3:</u> Multiplying $(1-\Delta\hat{A})\,\widehat{\max(A)}$ by the Heaviside step function $\mathrm{H}(-\varepsilon_r^{max}-1)$ simultaneously promotes high peak absorptance while damping large delay-induced swings $\Delta\hat{A}$ across $\Delta\tau$ in [0, 10] ps and enforces the $\varepsilon_r^{max} < -1$ condition required for bound surface plasmon polaritons at an air-Ni interface ($\varepsilon_d$=1). Index I3 defines regimes that provide strong, pulse-delay-insensitive optical absorption strictly within the metallic domain capable of supporting bound SPPs. As shown in Fig. 3c, this metric reflects the broad $\lambda_L$-dependent profile of Fig. 3a, reaching a maximum at 310.9 nm and $\Delta\tau$ = 1.31 ps; by contrast, it manifests a distinct sharp lower cutoff near the bottom of the wavelength axis where $\varepsilon_r^{max} < -1$ disappears (i.e. $\mathrm{H}(-\varepsilon_r^{max} - 1)$ vanishes). This demonstrates that although short-to-mid wavelengths sustain strong, $\Delta\tau$-insensitive absorption, the $\mathrm{H}(-\varepsilon_r^{max} - 1)$ condition eliminates regimes incapable of supporting bound SPPs. In contrast to the behaviour observed for Indices I1 and I2, the optimum in I3 reflects the suppression of transient absorptivity $\Delta\hat{A}$ alongside increased peak absorptance $\widehat{\max(A)}$ strictly within the bound SPP metallic regime. Thus, a minimisation of $\Delta\hat{A}$ while sustaining strong absorption leads to a stabilization of the optical energy coupling across the double-pulse sequence without compromising bound-SPP propagation, establishing a robust regime for reproducible surface heating and plasmonic coupling during multi-pulse exposure.

D. <u>Index I4:</u> Scaling the normalized plasmonic ratio $\widehat{R_{SPP}}$ by $(1 - \Delta\hat{A})$ links the number of sustained plasmonic cycles to stability of optical absorption across pulse delays. This index identifies parameter combinations where plasmonic modes sustain relatively low relative damping across oscillation cycles without suffering large absorptance fluctuations $\Delta\tau$ varies. Unlike results shown in Fig. 3a and Fig. 3c, Fig. 3d moves the maximum response into the near-infrared ($\lambda_L$= 896.4 nm and $\Delta\tau$ = 6.03 ps), forming a broad high-intensity band across ~700-1030 nm while remaining suppressed at shorter wavelengths and below the bound-SPP cutoff. This behaviour, directly, reflects reduced interband damping and stronger negative real permittivity toward 1030 nm which favor higher $\widehat{R_{SPP}}$ and sustained plasmonic performance at longer wavelengths and wider pulse separations.

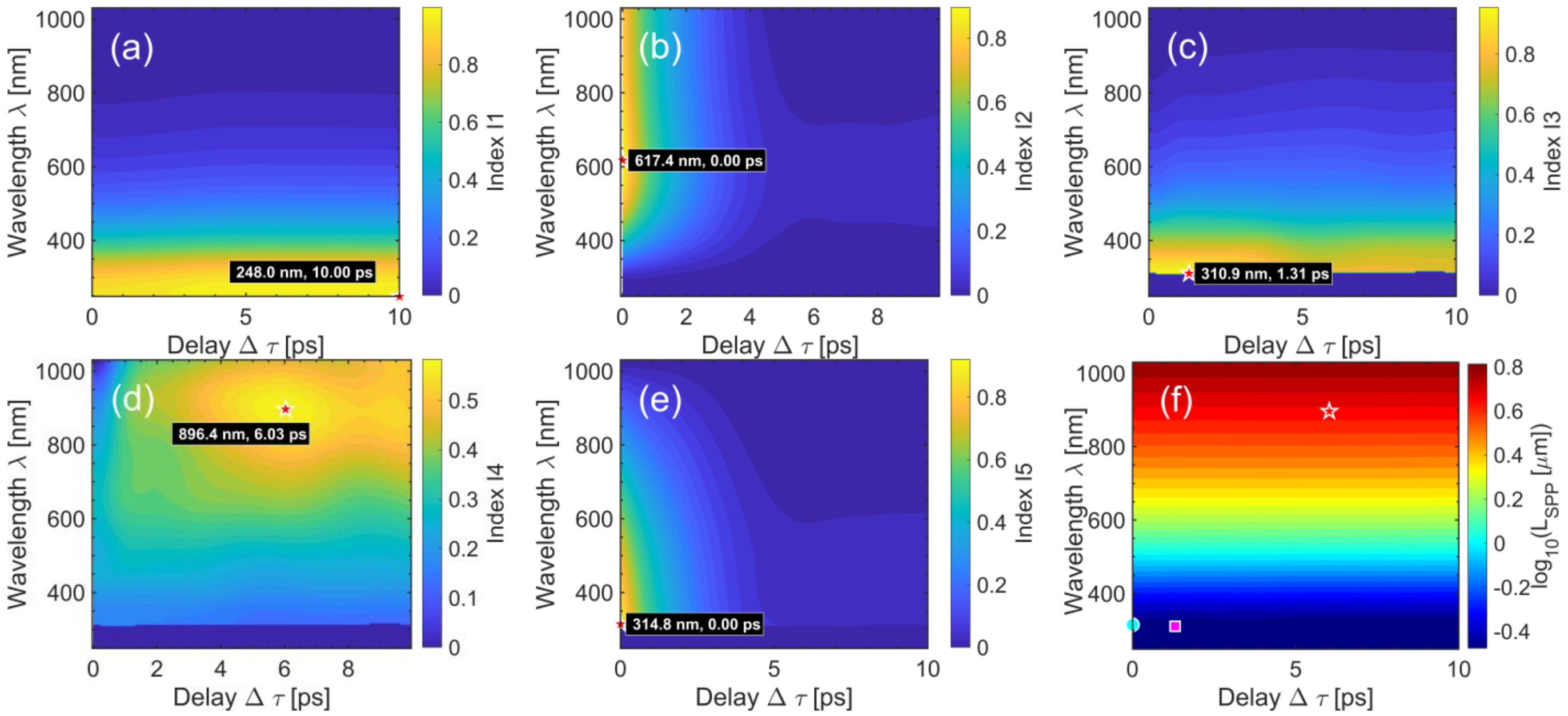

**Figure 3:** Parameter-space maps ($\lambda_L$ in [0.248, 1.03] μm, $\Delta\tau$ in [0, 10] ps, $T<T_{melt}$ = 1728 K) of metrics I1-I5 and SPP propagation length evaluated from $\varepsilon_r^{max} + i\varepsilon_i^{max}$: (a) $I1=(1-\widehat{F_{th}})\ \widehat{\max(A)}$, peak at (248 nm, 10 ps), (b) $I2=\ \widehat{T_e^{max}}\ |\varepsilon_r^{max}|/\widehat{\varepsilon_i^{max}}$, peak at (617.4 nm, 0.0 ps), (c) $I3=(1-\Delta\hat{A})\ \widehat{\max(A)}\ \mathrm{H}(-\varepsilon_r^{max}-1)$, peak at (310.9 nm, 1.31 ps), (d) $I4=\ \widehat{R_{SPP}}\ (1-\Delta\hat{A})$, peak at (896.4 nm, 6.03 ps), (e) $I5=\ (1-\widehat{\delta_{air}})\ \widehat{T_e^{max}}$, peak at (314.8 nm, 0.00 ps) and (f) $log_{10}(L_{SPP})$ for bound air-Ni SPPs ($\varepsilon_r^{max}$<-1) with symbols marking the optima from (c)-(e).

E. <u>Index I5:</u> Combining $(1 - \widehat{\delta_{air}})$ with the normalized peak electron temperature $\widehat{T_e^{max}}$ directly connects shorter evanescent field penetration into air (smaller normalized decay length $\widehat{\delta_{air}}$, yielding larger (1-$\widehat{\delta_{air}}$) to increasing electronic excitation. Index I5 captures tight near-field localization at the air-Ni interface coinciding with strong non-equilibrium electron heating. According to Fig. 3e, Index I5 manifests peaks sharply at $\lambda_L$=314.8 nm and $\Delta\tau=0$, decaying rapidly with increasing pulse delay $\Delta\tau$ and remaining low across most of the ($\lambda_L$, $\Delta\tau$) map. Thus, zero-delay short-wavelength irradiation combines strong carrier heating with tight transverse mode confinement close to the plasmonic cutoff, in sharp opposition to the weakly damped near-infrared SPP regime in Fig. 3d. Thus, the spatial localization of optima manifested in I1-I5 across ($\lambda_L$, $\Delta\tau$) directly reflects the underlying band-structure and relaxation physics of Ni and provides concrete design rules for ultrafast laser applications.

In Fig.3f, a correlation of the $log_{10}(L_{SPP})$ is performed across $\lambda_L$ in [0.248, 1.03] μm and $\Delta\tau$ in [0, 10] ps using the transient complex permittivity $\varepsilon_r^{max} + i\varepsilon_i^{max}$ to capture the order-of-magnitude longitudinal propagation length of bound surface plasmon polaritons at the air-Ni interface before ohmic and interband losses attenuate the mode. A logarithmic scale is chosen because $L_{SPP}$ spans sub-micrometer to multi-micrometer scales across the parameter space, preserving clear contrast across both high-loss and low-damping regimes without sacrificing detail at small values. In particular, $log_{10}(L_{SPP})$ reflects how strongly reactive screening and damping balance in bulk nickel under non-equilibrium electron-lattice excitation: values remain lowest in the ultraviolet/short-wavelength region where strong damping restricts propagation to sub-micrometer distances, rise smoothly toward longer wavelengths near 1030 nm where stronger negative real permittivity and reduced relative damping extend propagation reach (approaching ~0.8 on the $log_{10}$ scale which is approximately equal to 4.68 μm) and remain almost invariant along $\Delta\tau$ at fixed $\lambda_L$, showing that laser wavelength determines the reference propagation regime while pulse delay provides secondary modulation.

The spatial distribution of the metrics I1-I5 across the ($\lambda_L$, $\Delta\tau$) parameter manifold elucidates the competing physical mechanisms governing ultrafast double-pulse excitation in bulk nickel. More specifically, the excitation wavelength $\lambda_L$ establishes the primary electronic and electrodynamic regime describing short-wavelength $3d \rightarrow sp$ interband transition ($\lambda_L$<450 nm) from near-infrared Drude-dominated free-carrier screening ($\lambda_L \rightarrow$1030 nm) whereas the interpulse separation $\Delta\tau$ acts as a temporal control parameter that modulates non-equilibrium carrier relaxation and transient permittivity across the ~1-2 ps electron-phonon thermalization timescale. Because these coupled optical, thermal and plasmonic responses exhibit inherent physical constraints, no singular operating point ($\lambda_L$, $\Delta\tau$) can simultaneously satisfy all metrics. By contrast, an efficient process optimization necessitates isolating distinct, physically decoupled operating regimes: ultraviolet multi-picosecond pulse sequences (I1, I3) to achieve high-efficiency, thermally stabilized energy deposition below the melting threshold; temporally coincident visible excitation (I2) to maximize transient electronic temperature and reactive-to-dissipative dielectric contrast for active magneto-plasmonic modulation; zero-delay near-ultraviolet irradiation (I5) to couple strong electronic excitation with sub-wavelength evanescent field confinement; and, finally, delayed near-infrared excitation (I4) to suppress interband damping and sustain coherent, multi-cycle SPP propagation required for deterministic LIPSS formation [23-25]. While Indices I1, I3 and I4 systematically identify well-known optothermal and plasmonic regimes including sub-threshold ultraviolet absorptance [13, 14], picosecond delay-insensitive energy coupling and low-loss near-infrared SPP coherence for deterministic LIPSS [9, 10, 23-25], Indices I2 ($\lambda_L$ = 617.4 nm, $\Delta\tau$=0 ps) and I5 ($\lambda_L$ = 314.8 nm, $\Delta\tau$=0 ps) identify distinct, previously unexplored zero-delay windows for active magneto-plasmonic modulation and tightly confined interfacial near-field excitation.

In terms of the theoretical framework, substituting the computationally and expensive TTM parameter calculations with an efficient, continuously differentiable feedforward neural surrogate ($R^2 > 0.9998$) enables high-resolution reconstruction of combined thermophysical and dielectric response surfaces at negligible computational cost. While the present approach is aimed to evaluate planar air-Ni interfaces up to the equilibrium lattice melting threshold, the analytical differentiability of the surrogate architecture is expected to facilitate gradient-based inverse design and provide a basis for incorporating surface roughness feedback, thin-film geometric confinement and multi-pulse incubation dynamics.

In summary, we have established an integrated neural-surrogate and analytical plasmonic framework that resolves the multiscale optothermal and interfacial SPP dynamics of bulk nickel under double-pulse femtosecond irradiation. By projecting eight combined TTM quantities onto five normalized multi-objective indices spanning ($\lambda_L$ in [0.248, 1.03] μm, $\Delta\tau$ in [0, 10] ps, this work identifies key parameters that characterise the interplay among energy efficiency, hot-electron generation, absorptivity stability, near-field localization and plasmonic coherence. These results establish rigorous, quantitative design criteria for predictive ultrafast laser nanopatterning, active nanophotonics and magneto-plasmonic device engineering.

This research work was supported from Horizon Europe, the European Union’s Framework Programme for Research and Innovation, under Grant Agreement No. 101057457 (METAMORPHA) and European Projects Lasers4EU (Grant agreement ID: 101131771) and RIANA (Grant agreement ID: 101130652).

*Data Availability:* The data underlying the results presented in this paper are not publicly available at this time but may be obtained from the authors upon reasonable request.

***Supplementary material for***

# Tailoring Ultrafast Optothermal and Surface Plasmon Polariton Regimes in Nickel via Double-Pulse Femtosecond Excitation and Neural Surrogate Modelling

George D. Tsibidis[1,a)]

[1]*Institute of Electronic Structure and Laser (IESL), Foundation for Research and Technology (FORTH), Vassilika Vouton, 70013, Heraklion, Crete, Greece*

b) Authors to whom correspondence should be addressed: tsibidis@iesl.forth.gr

## 1. Multi-output neural network surrogate parity validation across all TTM simulations for eight target metrics

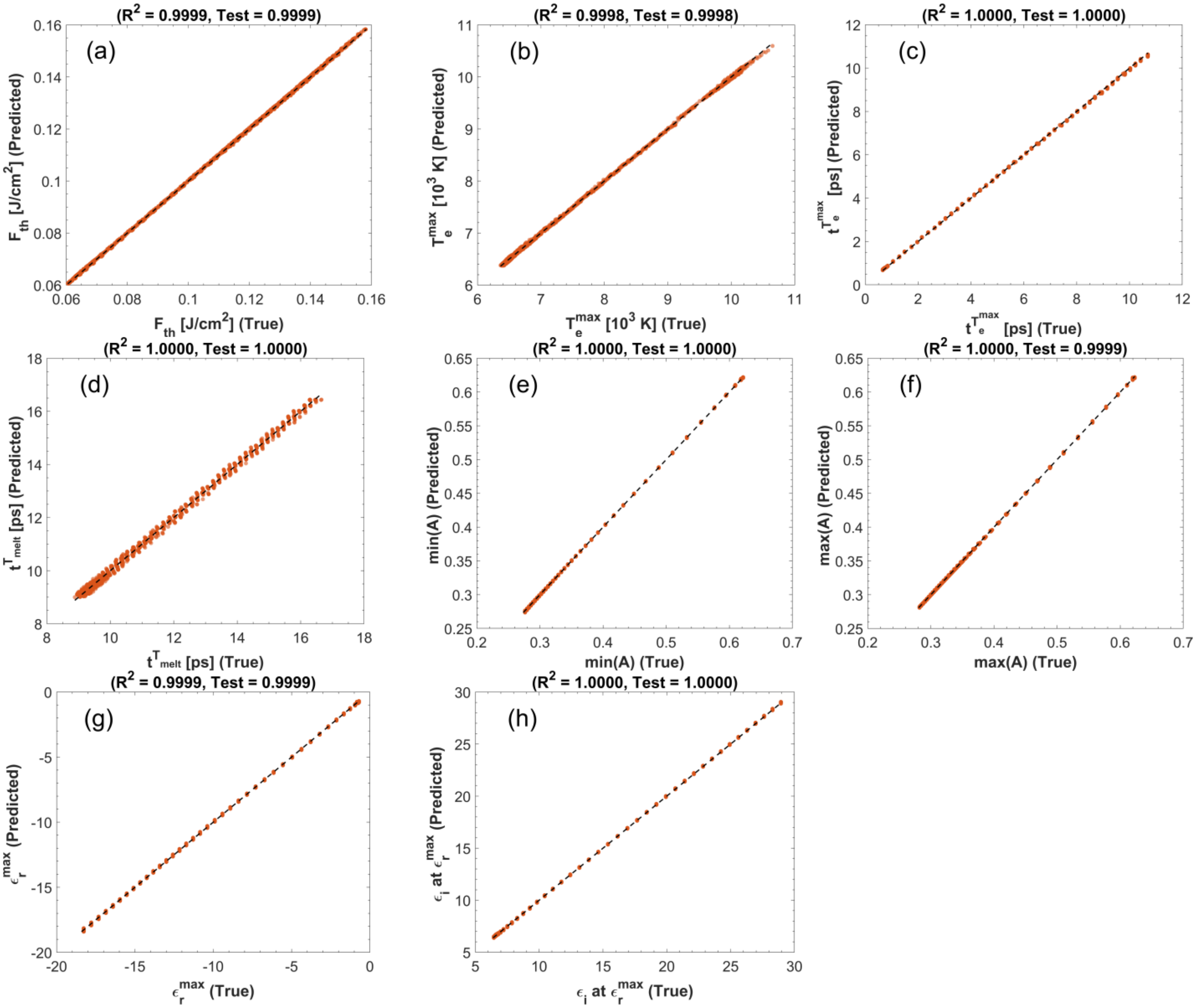

**Figure SM1:** Multi-output neural network surrogate parity validation across all TTM simulations for eight target metrics: (a) $F_{th}$, (b) $T_e^{max}$, (c) $t^{T_e^{max}}$, (d) $t^{T_{melt}}$, (e) min($A$), (f) max($A$), (g) $\varepsilon_r^{\max}$ and (h) $\varepsilon_i^{\max}$. *Dashed* black lines denote ideal unity parity ($y_{predicted}=y_{true}$) that is confirmed from $R^2 \geq 0.9999$.

Evaluated across both the full design grid and the test partition, the trained neural surrogate achieves high predictive accuracy across all eight physical quantities ($R^2$>0.9998 across both training and testing cases), enabling instantaneous reconstruction of continuous, high-resolution response surfaces over a dense 200×200 ($\lambda_L$, $\Delta\tau$) grid (Fig. SM1).

## 2. Comparison of results with previous works

| Previous Work | Relative Index | Results | Previous Works’ Results | Comparison |
|---|---|---|---|---|
| Ref. [12] | I1, I3 (Secondary: I4) | $F_{th}$ ≈ 0.06-0.16 $J/cm^2$ (248-1030 nm, $\Delta\tau \in$ [0, 10] ps); $\tau_{e\text{-}ph}$ ≈ 1-2 ps; $t^{T_{melt}}$ ≈ 9-16.5 ps | Bulk limit $F_{th}$ ≈ 0.06-0.16 $J/cm^2$ (UV-NIR); <10-15% variation across $\Delta\tau \in$ [0, 10] ps; $\tau_{e\text{-}ph}$ ≈ 1-2 ps | Closest quantitative match across the full ($\lambda_L$, $\Delta\tau$) grid using the same coupled TTM + dynamic $\varepsilon(\omega, t)$ framework. |
| Ref. [11] | I1 (Secondary: I3) | $F_{th}$ ≈ 0.06 $J/cm^2$ (UV) to ~0.15-0.16 $J/cm^2$ (NIR) at $\tau_p$ = 170 fs | Bulk saturation ($d \geq$ 100 nm) at $F_{th}$ ≈ 0.06 $J/cm^2$ (UV) to 0.14-0.15 $J/cm^2$ (800-1030 nm), $\tau_p$ ~ 170 fs | Directly confirms single-pulse bulk melting threshold scaling across UV-to-NIR wavelengths. |
| Ref [26] | I1 (Secondary: I2) | At 800 nm: $F_{th}$ ≈ 0.13 $J/cm^2$ (melting onset at $T_{melt}$ = 1728 K) | At 800 nm: $F_{th}$ ≈ 0.12-0.14 $J/cm^2$ (TTM); $F_{abl}$ = 0.32 ± 0.02 $J/cm^2$ (100 fs), 0.384 ± 0.03 $J/cm^2$ (150 fs) | $F_{th}$ matches 800 nm value (~0.13 $J/cm^2$); crater ablation fluence is ~2.5× higher than $F_{th}$. |
| Ref. [13, 14] | I1 (Secondary: I2) | At 248-400 nm: $F_{th}$ ≈ 0.06-0.08 $J/cm^2$; $A$ ≈ 0.45-0.65 (<450 nm) | At 400 nm (200 fs, d ≥ 100 nm $F_{th}$ ≈ 22 $mJ/cm^2$ (~0.046-0.055 $J/cm^2$ incident for A ≈ 0.45-0.48) | Experimental bulk-film melting threshold at 400 nm closely aligns with short-wavelength $F_{th}$ (~0.06 $J/cm^2$). |
| Ref. [1] | I1, I3 (Secondary: I4) | $A$ ≈ 0.45-0.65 (<450 nm) to ~0.27-0.32 (1030 nm); $\varepsilon_r^{\max}$ down to ~ -18 | $A$ ≈ 0.50-0.60 (<450 nm) to ~0.28-0.33 (800-1030 nm) up to $T_e$ ~ 10,000 K (250-1000 nm) | Ab initio DFT + TTM confirms interband-to-Drude absorptivity crossover and high-$T_e$ dielectric behavior. |
| Ref. [16] | I2 (Secondary: I1) | $T_e^{max}$ ≈ 10.0–10.8 × $10^3$ K ($\Delta\tau$ = 0 ps) dropping to 6.4-7.0 × $10^3$ K past $\tau_{e\text{-}ph}$ ≈ 1-2 ps | $G_{eL}^{(m)}$ ~ 3.6 × $10^{17}$ W $m^{-3}$ $K^{-1}$ (room T); $\tau_{e\text{-}ph}$ ≈ 1-2 ps at $T_e^{max}$ ≈ 7,000-11,000 K (up to 50,000 K) | Provides the $C_e(T_e)$ and $G_{eL}(T_e)$ tables governing ~1-2 ps thermalization drop in $T_e^{max}$. |
| Ref. [2] | I1 (Secondary: I4) | At 800 nm: $F_{th}$ ≈ 0.13 $J/cm^2$ (surface melting threshold) | At 800 nm (150 fs): $F_{th}$ ≈ 0.11-0.14 $J/cm^2$; $F_{abl/spall}$ ≈ 0.32-0.38 $J/cm^2$ | Confirms 800 nm $F_{th}$ below the higher-fluence spallation and ablation regime. |
| Ref. [27] | I3, I2 (Secondary: I1) | $T_e^{max}$ drops past ~1-2 ps; $t^{T_{melt}}$ ≈ ≈ 9-16.5 ps across $\Delta\tau \in$ [0, 10] ps; I3 peak at 310.9 nm, 1.31 ps | 800 nm, 100 fs, $\Delta\tau$ = 0-10 ps, $T_e^{max}$ > 10,000 K ($\Delta\tau$ = 0 ps), drops past ~2-4 ps; $t^{T_{melt}}$ ~ 8-15 ps; +34% depth at 3-4 ps | Matches delay-dependent $T_e^{max}$ decay and melting onset shift, though evaluated at 800 nm rather than 310.9 nm. |
| Ref. [28] | I4 (Secondary: I3) | I4 peak at (896 nm, 6.03 ps), $L_{SPP}$ ≤ 4.68 μm; I3 peak at (310.9 nm, 1.31 ps) in Re[ε] < -1 regime | $Re[\varepsilon]$ < -1 bound SPP regime; uniform LIPSS favored at $\Delta\tau$ ≈ 5-10 ps in near-IR | Qualitative agreement on delayed (5-10 ps) SPP stabilization for LIPSS. |
| Ref. [29, 30] | I1<br>(Secondary: I3) | Nearly invariant $F_{th}$ across $\Delta\tau \in [0, 10]$ ps | 800 nm, 100-150 fs, $\Delta\tau$=0-100 ps: flat threshold for $\Delta\tau \leq 10$ ps; rarefaction/plume effects at $\Delta\tau$ > 10-50 ps | Explains why $F_{th}$ remains nearly flat up to 10 ps prior to hydrodynamic rarefaction and plume shielding. |
| Ref. [31-33] | I1<br>(Secondary: I3) | $F_{th} \approx 0.13$ $J/cm^2$ at 800 nm, invariant across $\Delta\tau \in [0, 10]$ ps | Pure Ni $F_{abl} = 0.30 \pm 0.03$ $J/cm^2$ (775 nm, 180 fs); flat threshold plateau for $\Delta\tau$ = 0.05-10 ps | Experimental confirmation of short-delay (≤10 ps) threshold stability, with ablation fluences above $T_{melt}$. |

**Table 1:** Comparison of results with previous works.

## 3. Thermophysical and optical properties

The calculation of the dielectric function for Nickel is based on the analysis by Rakic et al. via the use of Drude-Lorentz model DL (where both interband and intraband transitions are assumed) [34] considering a temperature dependence of the reciprocal of the electron relaxation time $\tau_e$ (i.e. $\tau_e = [A_e(T_e^{(m)})^2 + B_e T_L^{(m)}]^{-1}$) [35]. The refractive index of the metal investigated in this study (at 300 K) is given in Table 2. The rest of the thermophysical properties required for the investigation of the ultrafast dynamics (Eqs.1 in the main text) is shown in Table 2

| Parameter | Ni |
|---|---|
| $\tilde{N}_m$ | DL<br>[34] |
| $G_{eL}^{(m)}$<br>[$Wm^{-3}K^{-1}$] | Ab-Initio<br>[16] |
| $C_e^{(m)}$<br>[$Jm^{-3}K^{-1}$] | Ab-Initio<br>[16] |
| $C_L^{(m)}$<br>[$\times 10^6$ $Jm^{-3}K^{-1}$] | 4.3<br>[13] |
| $k_{e0}^{(m)}$<br>[$Wm^{-1}K^{-1}$] | 90<br>[13] |
| $A_e$<br>[$\times 10^7$ $s^{-1}K^{-2}$] | 0.59<br>[36] |
| $B_e$<br>[$\times 10^{11}$ s-1K-1] | 1.4<br>[36] |
| $T_{melt}$<br>[K] | 1728<br>[37] |

**Table 2:** Optical and thermophysical properties of Ni (*DL* stands for Drude-Lorentz model.